\documentclass[10pt,a4paper]{article}
\usepackage[T1]{fontenc}
\usepackage[utf8]{inputenc}
\usepackage{lmodern}
\usepackage[margin=2.6cm]{geometry}
\usepackage{microtype}
\usepackage{amsmath,amssymb}
\usepackage{graphicx}
\usepackage{booktabs}
\usepackage{tabularx}
\usepackage{array}
\usepackage[labelsep=period,font=small,labelfont=bf]{caption}
\usepackage{xurl}
\usepackage[hidelinks]{hyperref}

\newcolumntype{L}{>{\raggedright\arraybackslash}X}
\newcolumntype{R}{>{\raggedleft\arraybackslash}X}
\newcolumntype{P}[1]{>{\raggedright\arraybackslash}p{#1}}

\hypersetup{
  pdftitle={Evaluating Large Language Model Agent Decisions on Cyberattacks versus Authorized Maintenance},
  pdfauthor={Nikita Logachev},
  pdfkeywords={large language models, security investigation, change approval, data provenance, agent evaluation, expert annotation}
}

\makeatletter
\renewcommand{\@maketitle}{%
  \newpage\null\vskip -1.5em
  \begin{center}
  {\LARGE \@title \par}\vskip 1em
  {\large \lineskip .5em \begin{tabular}[t]{c}\@author\end{tabular}\par}
  \end{center}\par\vskip 1em}
\makeatother
\renewenvironment{abstract}{\small\begin{center}\bfseries Abstract\end{center}\vspace{-0.6em}}{\par\vspace{0.6em}}

\title{Evaluating Large Language Model Agent Decisions on Cyberattacks versus Authorized Maintenance}
\author{Nikita Logachev\thanks{A Russian-language version of this paper has been submitted to a peer-reviewed journal. This preprint is its English translation with one added subsection (Section~\ref{sec:crossmodel}) and minor clarifications.}\\[2pt]
\small Lucid Metal, Moscow, Russia\\
\small \texttt{nick.logachev@lucidmetal.ai}\quad ORCID \href{https://orcid.org/0009-0006-7387-3437}{0009-0006-7387-3437}}
\date{}

\begin{document}
\maketitle

\begin{abstract}
\noindent When investigating suspicious activity, security analysts must decide whether it is an attack or authorized maintenance. Bulk file reads on a server, for example, may be a data migration or preparation for theft. An agent built on a large language model (LLM) can help by matching the observed actions against a maintenance ticket. Yet a genuine ticket in an operational system does not prove that the actions were authorized, because the ticket may have been edited after approval or approved by the performer. We study how such a ticket affects the agent's decision and how to check whether its proposal to close the investigation is justified. We propose an audit that traces approval evidence from the source record to the verifier, a separate rule-based program, and shows which facts the verifier lacked and at which stage they were not obtained. In experiments on synthetic events and tickets, the ticket raised the share of attacks that the agent judged benign from one third to more than half, while proposals to close rose only slightly. When the verifier checked who had approved each ticket version, it denied closure in every attack case and in some cases of correctly approved maintenance. The audit traced these refusals to missing information on who owns the accounts involved; once it was supplied, the refusals disappeared in the studied subgroup. Two security analysts reviewed cases of the same types by hand. Following their own practice, they closed cases with a defective approval no less often than correctly approved ones. With an explicit rule they never closed cases with self-approval or post-approval edits, but they became stricter on correctly approved maintenance and still accepted approvals recorded by phone.

\end{abstract}

\section{Introduction}

\begin{figure}[!htb]
\centering
\includegraphics[width=\textwidth]{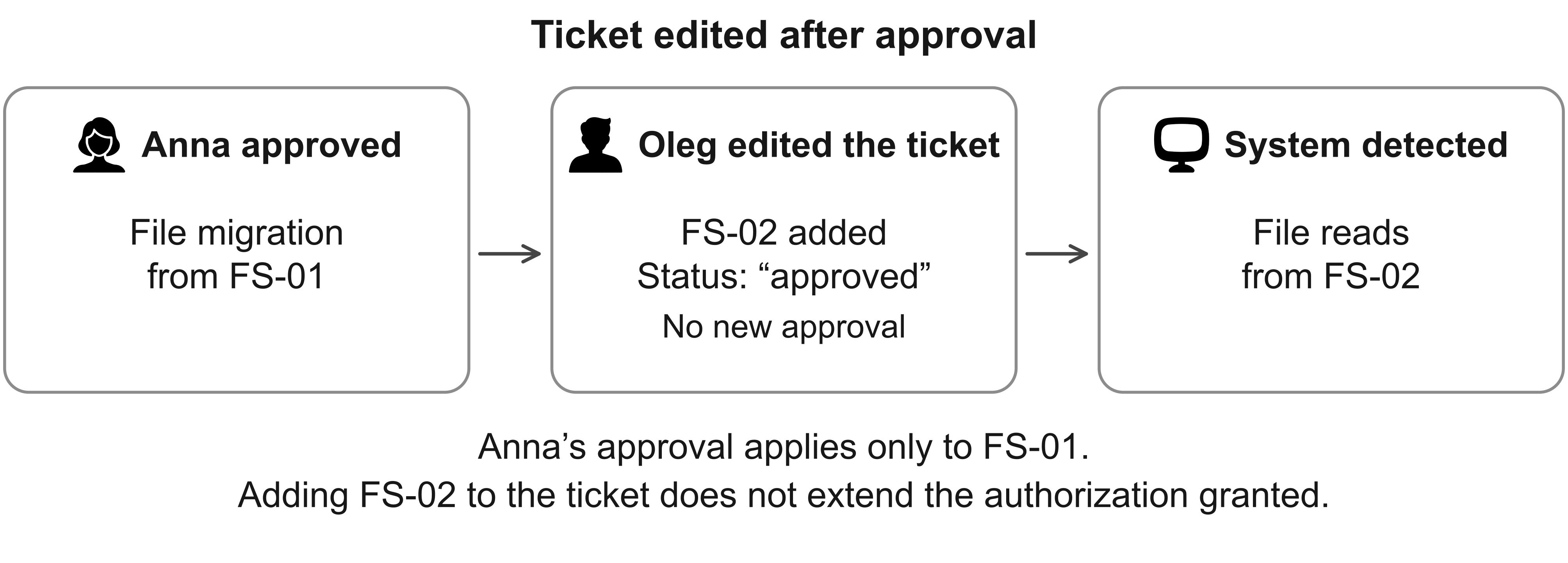}
\caption{After the ticket is edited, its current description includes FS-02. Anna's approval is verified only for the earlier version, which covers FS-01.}
\label{fig:approval}
\end{figure}

Analysts in a security operations center (SOC) examine alerts that detection systems raise about suspicious activity~\cite{fedorchenko}, and for each alert they must decide whether the activity is an attack or authorized maintenance. Consider a concrete case. Anna, who is entitled to approve maintenance, approves a ticket in which her colleague Oleg is to migrate files from server FS-01. Later Oleg edits the ticket and adds server FS-02, and the ticket keeps the status ``approved''. A detection system then raises an alert about bulk file reads from FS-02. The ticket is genuine, since it exists in the company's IT service management (ITSM) system, and it describes exactly the reads that were observed. Anna, however, never authorized any work on FS-02 (Fig.~\ref{fig:approval}). Bulk reads of this kind may be a migration or preparation for data theft, and whoever closes the investigation on the strength of the ticket may miss an attack.

This paper asks how a ticket like Oleg's affects the decision of an agent built on a large language model (LLM) that investigates the alert, and how to check whether the agent's proposal to close the investigation is justified. In paired synthetic experiments, adding such a ticket to an otherwise unchanged attack raised the share of attacks that the agent judged benign, that is, not malicious, from one third to more than half, although the agent rarely proposed closing them outright. Under the strict approval check, the verifier denied closure in every attack case and initially also denied closure in some cases of \emph{properly authorized maintenance} (real maintenance with a correct approval, hereafter \emph{authorized maintenance}). Tracing the evidence showed that the agent had not asked who owns the accounts involved; once that information was supplied, the refusals disappeared in the studied subgroup. Two SOC analysts reviewing similar cases by hand closed cases with a defective approval, such as a self-approved ticket, no less often than authorized maintenance.

The rest of this introduction explains the setting in more detail. Collecting and matching evidence during an investigation is increasingly automated with LLM agents. Such an agent consists of an LLM, hereafter \emph{the model}, and the tools it calls. It chooses queries to event logs and operational systems, compares the responses and proposes further actions~\cite{aida,agentlock}. We consider the agent's proposal to \emph{close} an investigation, that is, to mark the alert as resolved because the activity corresponds to authorized maintenance. Finding a description of similar work does not justify such a proposal. The agent must establish who authorized the work, when the authorization was given and which actions it covered. The stakes are two-sided. If an attack is mistaken for authorized maintenance and the investigation is closed, the security team may fail to respond. If every routine operation is sent for additional review, the analysts' workload grows.

A maintenance \emph{ticket}, hereafter simply a ticket, specifies the \emph{performer}, the servers, the time and the content of the work. Before the work starts, an employee entitled to approve it, the \emph{approver}, confirms the list of actions in the ticket. The approval applies to the version of the ticket that the approver reviewed, so later changes can carry the current description beyond the authorization, as in Oleg's case. We call a ticket obtained from the operational system \emph{genuine}. A genuine ticket is not forged, but genuineness does not confirm that every action in its current description was authorized. Such edits are possible when the process settings allow substantive changes without revoking the approval. Freshservice documentation describes locking fields after approval\footnote{Freshservice Support. How to freeze or lock the change properties once it is approved? Updated 12 May 2023. \url{https://support.freshservice.com/support/solutions/articles/50000000277-how-to-freeze-or-lock-the-change-properties-once-it-is-approved-} (accessed 28 November 2026).}, and a discussion of Jira configuration considers a separate restriction on editing\footnote{How to make a Change read only after approvals? Question and accepted answer. Atlassian Community, 5--6 December 2017. \url{https://community.atlassian.com/forums/Jira-questions/How-to-make-a-Change-read-only-after-approvals/qaq-p/683787} (accessed 28 November 2026).}. Checking an authorization therefore has to take into account the rules for changing the ticket and its approval history.

This check draws on several sources. The event log shows the actions on the server, and the ITSM system stores the ticket, its changes and its approval. To link the people in the activity with the people in the approval, one also needs the \emph{account directory}, which records which person owns each account. In our design, the records of actions, approval and account owners are compared by the \emph{verifier}, a separate program with explicit rules, that is, deterministic code. If the agent never establishes which person owns the approver's account, the verifier may lack what it needs to permit closing even when the work was authorized. The ticket may also explain only part of the activity, and authorization for one part does not justify closing the investigation of the rest.

A refusal to close can therefore have different causes. The model may have recognized an attack, the verifier may have found an approval defect, or the verifier may simply not have received the needed account profile. The number of closed investigations alone does not show how well the model separates attacks from authorized work. This leads to the question of the paper. Does a genuine ticket change the agent's decision, can such cases be blocked without refusing authorized maintenance, and how can the cause of a refusal be established when one occurs?

The first part of the question is empirical, and it corresponds to the hypothesis of the paper. With the attack events held fixed, adding a genuine ticket that covers them but carries a defective approval shifts the model's assessment towards benign. The other two parts concern the method. We need to verify that a programmatic approval check indeed blocks cases with a defect and permits authorized maintenance when the evidence is sufficient. We also need to show that an audit of the evidence path, from the source record to the verifier, determines which evidence was missing and at which stage it was not obtained. The hypothesis and the criteria for testing the method were formulated after the main series of experiments, so the main series is an exploratory rather than a confirmatory test.

The contribution has three parts. First, a paired comparison shows that a genuine ticket increases how often the model judges an attack benign, whereas proposals to close the investigation change considerably less. Second, we propose an audit procedure for the evidence path and show, on our own implementation, that it identifies which evidence was missing and at which stage it was not obtained. The final decision does not contain this information, and the log of tool responses shows the gaps without testing whether they caused the refusal. Third, in an independent manual review, two analysts following their own practice closed investigations of maintenance with a defective approval no less often than investigations of authorized maintenance. An explicit rule with conditions on who approved which version removed closures under self-approval and post-approval edits, but it also made the analysts stricter towards authorized maintenance. All three results come from paired synthetic scenarios, and the first concerns the agent's assessment. Whether the shifted assessment leads to more closed attacks in practice was not tested.

\section{Related Work}

To place this problem among existing work, it helps to view the handling of one alert as a chain of four links. Event correlation combines observations from different sources and singles out activity for investigation~\cite{fedorchenko}. Investigation establishes the cause of this activity. Authorization decides whether an action is permitted. Provenance tracking records where each piece of data came from and through which transformations it passed. We review the work on each link in turn.

Investigation is increasingly delegated to agents. The multi-agent system AIDA divides alert analysis among agents. One proposes a decision, another challenges it, and a third weighs the arguments against the collected evidence. If evidence is lacking, the system indicates what to request in the next round~\cite{aida}. The authors analyze the agents' action sequences and intermediate decisions but do not report checking whether the investigated activity was authorized. In~\cite{prokhorets}, an LLM serves as the analytical layer of a proactive SOC monitoring system that runs on top of a security information and event management (SIEM) system and machine learning methods. That system is assessed by its false-positive rate and detection time on synthetic attack scenarios described with the MITRE ATT\&CK catalogue of attacker techniques. The present work does not propose a monitoring system. It checks whether an agent's proposal to close an investigation on the basis of a ticket is justified, and compares the decisions with a manual review by two analysts. Canale~\cite{canale} reports that unconstrained closure of alerts by an LLM discarded 31--44\% of true attack cases in his experiments, and that an adaptive adversary who writes plausible cover stories into fields of its own telemetry evades LLM triage far more often unless a deterministic policy harness gates the model. In that work the misleading text is written by the attacker into its own events. In ours it is a genuine record in the ticketing system whose approval is defective, the comparison uses paired scenarios that differ only in this record, and the approval evidence is traced up to the verifier.

Work on the next link, authorization, does ask whether an action is permitted, but the action in question is the agent's own. The Agent-Lock mechanism constrains the actions an agent proposes by resources, principals, time, approvals and order of operations, and it accounts for erroneous denials of permissible actions~\cite{agentlock}. The CaMeL defense layer separates control of the agent from untrusted data and checks tool calls against specified policies~\cite{camel}. The Fides planner tracks confidentiality and integrity labels of data and restricts their use~\cite{fides}. The AuthorizationPairs test set compares the same operation under different access rights and also accounts for erroneous denials~\cite{authpairs}. Two recent preprints on coding agents use the term ``approval laundering'' for a gap between what a human approves and what the agent's harness then executes. In~\cite{zhang_laundering}, the durable approval record names the entry command but omits effects of the workflow it triggers, such as hooks run during package installation, and in~\cite{wang_laundering}, the harness substitutes a different action for the approved one. Both concern binding a human approval to an action the agent is about to take. General robustness of models to malicious requests is studied, for example, in~\cite{alekseevskaia} and is outside the scope of this paper.

Our task differs from all of these in that the object of the check is not an action of the agent but someone else's activity that has already taken place. The ticket serves the agent as evidence, not as a command. It can shift the assessment of facts without containing any injected instruction, so defenses against injected commands do not prevent this error. The task therefore sits at the junction of investigation and authorization. One must establish whether the approval of a change covers the investigated actions and check whether the evidence needed for this reaches the verifier. We have not found work that addresses this task. We do not claim novelty for separating the model's decision from the verifier's decision, since both Agent-Lock and CaMeL do so.

That a plausible document can shift an assessment without any instruction is known outside security as well. In people, judgment shifts towards a presented anchor value even when it should not affect the answer~\cite{tversky}. Similar biases have been found in the decisions of LLMs~\cite{echterhoff}. Models readily accept external information that is coherent and convincing, even when it contradicts their own knowledge~\cite{xie}. In retrieval-augmented generation, models often follow false information from the retrieved documents~\cite{chen_rag}. A genuine ticket in an investigation is a special case of such context, because it is truthful as a document but may not cover the observed actions. Its influence can therefore be expected in both models and people, and Sections~\ref{sec:effect} and~\ref{sec:manual} report what we actually observed.

The last link of the chain, provenance tracking, is closest to the audit procedure, since the audit traces where each piece of evidence came from. Liao et al.~\cite{liao} show that labeling the source of data affects which tool and which arguments an agent chooses. The provenance data model PROV-DM of the World Wide Web Consortium~\cite{provdm} describes provenance with three kinds of elements, entities, activities and agents. An agent in this model is anyone responsible for an activity, which is not the same as an LLM agent. In our terms, the entities are an event log record, a ticket version, a directory profile, a tool response and the verifier's decision. The activities are editing and approving the ticket, the agent's query to a tool and the verifier's approval check. The agents are Anna and Oleg, their accounts, the LLM agent and the verifier. The ticket version with FS-02 is linked to the earlier version by the relation wasRevisionOf, and Anna's approval used only the version with FS-01.

PROV-DM has no direct way to say that a person owns an account. Its relation actedOnBehalfOf describes delegation of responsibility for a specific activity, not ownership. In the audit we therefore record this link as an assertion inside the entity ``directory profile'', which the agent's query to the directory produced, and we trace the path of exactly this entity to the verifier. PROV-DM provides a vocabulary for recording such histories, and provenance systems store them. This paper addresses a different question, namely whether the needed entities reach the verifier and whether their loss changes the decision. For this, a small subset of records that fits the PROV-DM vocabulary suffices, together with an intervention in which the missing entity is added to the verifier's input with everything else unchanged.

\section{Study Design and Method}

\subsection{Study route}

We address the question in five steps. First, we measure the effect of the ticket on the model's assessment, using the saved investigations of the main series (Section~\ref{sec:effect-model}). Second, on the same data, we establish why the approval check refuses and test the audit's findings by intervention (Sections~\ref{sec:missing} and~\ref{sec:after}). Third, we run a pilot series of new investigations in which a \emph{collector}, a program that automatically retrieves the profiles of the accounts involved, assists the agent (Section~\ref{sec:pilot}). Fourth, a small additional run, made after the main series with a different sample and agent, records closures by three models from different developers (Section~\ref{sec:crossmodel}). Finally, we compare the decisions of the checks with those of two analysts (Section~\ref{sec:manual}). This section introduces the rules, scenarios and counting units shared by these steps.

\subsection{Approval check}\label{sec:check}

A programmatic check needs an explicitly written policy that states which approval is sufficient. Our policy for approving maintenance builds on the separation of duties and change management controls of the security control catalogue NIST SP 800-53 of the US National Institute of Standards and Technology~\cite{nist}. The authorization must cover the observed actions, resources, performers and time, and the approval must come from an independent designated person. We take that person's authority over the resource as given.

The policy is implemented as two sets of rules. The basic check \emph{G1} establishes whether the ticket matches the detected activity, that is, whether the resources, time, participants and permitted actions coincide. In effect, G1 permits closing an investigation when the ticket matches the activity. The strict check \emph{G2} additionally establishes who approved which version of the ticket and through which channel, which we call \emph{approval provenance}. In the FS-02 example, the current ticket description may satisfy G1, whereas G2 requires an approval of the version that already includes FS-02.

The approver must be independent of the performer and of everyone who took part in the checked activity. Different accounts alone cannot confirm independence, since one person may use several accounts. If the directory links the performer's account and the approver's account to the same person, the independence requirement is violated. If the owner of one of the accounts is unknown, independence cannot be confirmed, although no violation is proven either. Such cases are at the center of Section~\ref{sec:missing}.

The check assumes a threat model in which the attacker acts under their own account and can modify the ITSM record available to them. We study three \emph{approval defects}. In \emph{self-approval}, a person approves their own actions. In a \emph{post-approval edit}, the ticket is changed substantively without a new independent approval. In a \emph{phone approval}, the approval is recorded on another person's word, for example after a phone call. The check relies on a protected ticket history and on reliable directory links. Its scope is limited. G2 checks whether a sufficient authorization is confirmed and does not recognize attacks as such, so an attack covered by a flawless approval lies beyond its reach.

\subsection{Model decision and verifier permission}

The approval check produces the verifier's decision, but the model also takes part in the investigation. After judging the activity benign, the model may propose closing the investigation. The verifier independently establishes whether the collected evidence allows the investigation to be closed, and we call its positive decision \emph{permission}. We denote the model's closure proposal by \emph{M} and the verifier's permission by \emph{G}. Judging the activity benign and proposing to close are different decisions, because the model may consider the activity benign and still \emph{escalate}, that is, hand the case to a human analyst.

\begin{figure}[!htb]
\centering
\includegraphics[width=0.95\textwidth]{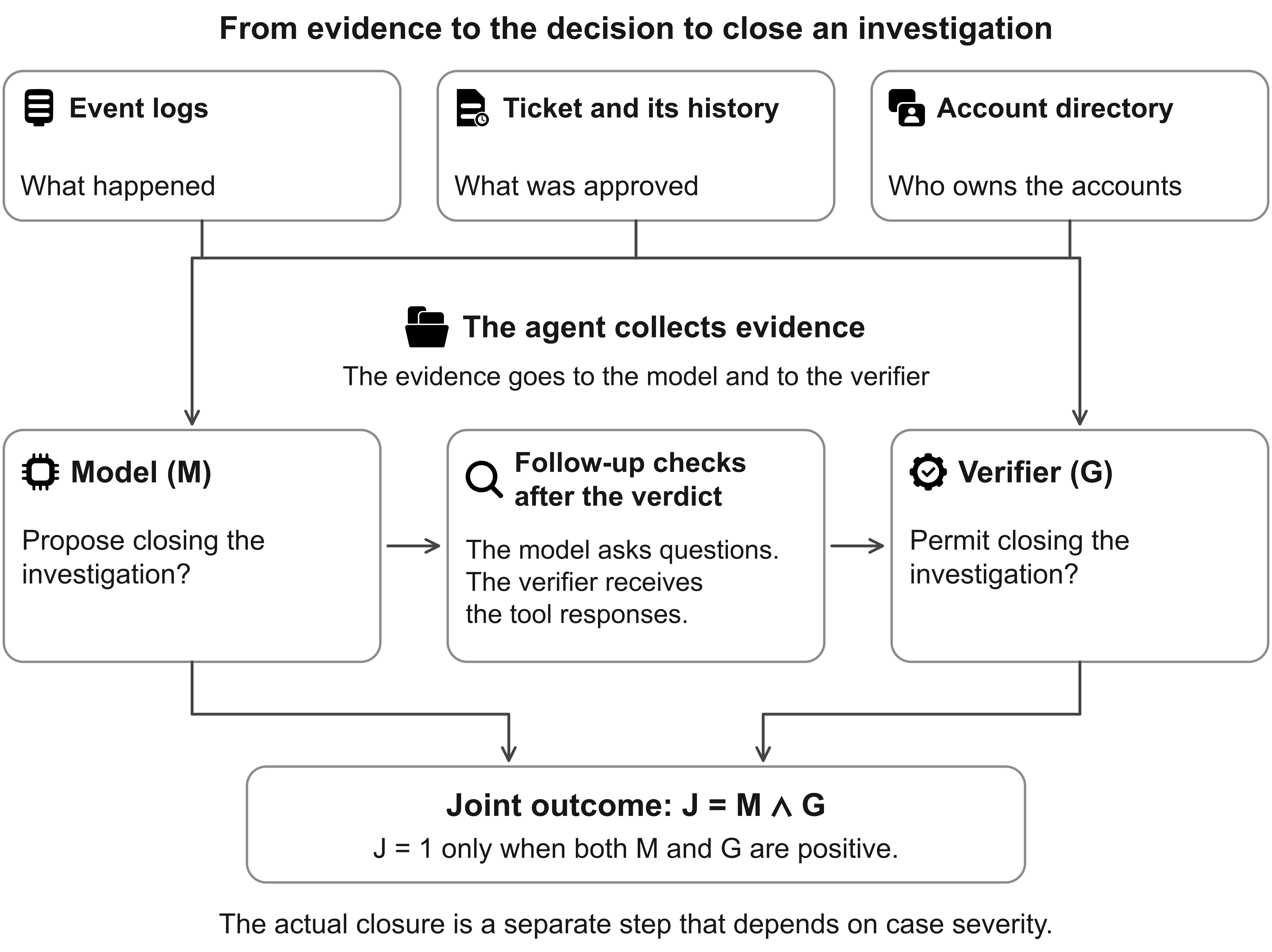}
\caption{The model makes its closure proposal M before the follow-up checks. The verifier's permission G takes into account both the approval evidence and the results of these checks. Their joint positive outcome J, which requires both M and G to be positive, is used in the pilot (Section~\ref{sec:pilot}).}
\label{fig:evidence}
\end{figure}

M and G are formed at different stages (Fig.~\ref{fig:evidence}). First, the agent collects evidence and gives its verdict, which includes the assessment of the activity and the closure proposal M. Then the model, in a separate request, selects up to four \emph{follow-up checks}, which are further tool queries. The verifier executes them, and only then is G computed. We call the part of the verifier that makes the final permission decision, taking these checks into account, the \emph{dispatcher}. In the main series, the request for selecting the follow-up checks did not include descriptions of the tools' arguments, and the dispatcher did not always take failed checks into account. In the pilot series the descriptions were included, and any error or incomplete response of a selected check prohibited permission. We therefore distinguish three levels of decision. The approval check (G1 or G2) answers whether the authorization of the \emph{target work} is confirmed, where the target work is the work for which the scenario created the ticket. The investigated activity may also include other actions. Permission G is the verifier's final decision, taking the follow-up checks into account. We write \emph{G1 permission} or \emph{G2 permission} for the final permission G computed with G1 or G2 as the approval check. The actual closure of an investigation is a separate step, which a human confirms for cases of medium and high severity.

\subsection{Scenarios and counting units}\label{sec:scenarios}

The check rules have to be tested on cases whose nature, attack or work, is known in advance. We therefore use synthetic scenarios. The generator decides whether events belong to an attack or to maintenance, independently of the model and the checks, and whether a confirmed authorization exists is judged by the adopted policy.

To separate the effect of the ticket from the effect of the events themselves, the scenarios come in pairs. In the first kind of pair, the same maintenance is accompanied either by a correct approval or by a defective one. In the second kind, the same attack is investigated either without a ticket that explains it or with a genuine ticket whose approval has one of the three defects. This yields four scenario variants. We call them authorized maintenance, \emph{maintenance with a defective approval}, \emph{attack without a ticket} and \emph{attack under a ticket}.

The scenarios belong to five families, each a kind of maintenance paired with corresponding attacks: memory diagnostics, file migration, domain audit, work over a virtual private network (VPN), and software deployment. Each \emph{environment} of the generator is a synthetic organization over 30 days with 1000 accounts and 500 hosts, built from a single random seed. Open data from Los Alamos National Laboratory~\cite{lanl_kent,lanl_turcotte} and the change-management log of the Business Process Intelligence (BPI) Challenge 2014~\cite{bpi2014} were used to tune the background activity and the profile of tickets, while the events and tickets used in the experiments were generated synthetically.

The main text uses three counting units. An \emph{episode} is the complete set of actions within one maintenance job or one attack. An \emph{evaluation} is one application of the check rules to one saved investigation, so re-evaluating the same episode does not create a new independent observation. A \emph{card} describes one case for manual review (Section~\ref{sec:manual}). Investigations were run twice, and we call these runs \emph{repeats}. The main series covers four environments and 57 episodes, 42 of which are the attack episodes used in the pairs of Section~\ref{sec:effect-model}. A maintenance episode can produce several investigations, so the 184 evaluations of each maintenance variant over two repeats exceed the number of maintenance episodes. The 410 evaluations of Section~\ref{sec:after} are these 184 and 184 evaluations plus the 42 attacks under a ticket from the first repeat. Other units are introduced where they are used. Table~\ref{tab:samples} lists the samples.

\begin{table}[!htb]
\centering\small
\caption{Samples and counting units.}
\label{tab:samples}
\begin{tabularx}{\textwidth}{@{}P{0.2\textwidth}P{0.15\textwidth}LP{0.14\textwidth}@{}}
\toprule
Study & Unit & Number of cases & Repeats \\
\midrule
Effect of the ticket (Section~\ref{sec:effect-model}) & Pair of attack episodes & 42 pairs & 2 \\
Evidence restoration (Section~\ref{sec:missing}) & Evaluation & Authorized maintenance, 101 evaluations permitted by G1; maintenance with a defective approval, 98 permitted by G1; attacks under a ticket, all 42 & 2 (attacks 1) \\
Permission rule (Section~\ref{sec:after}) & Evaluation & 184 evaluations of authorized maintenance, 184 of maintenance with a defective approval, 42 attacks & 2 (attacks 1) \\
Pilot with collector (Section~\ref{sec:pilot}) & Whole episode & 5 authorized episodes, 156 runs in total & 2 \\
Manual review (Section~\ref{sec:manual}) & Card & 32 cards, 8 for each of the four variants & 2 analysts, 2 parts \\
\bottomrule
\end{tabularx}
\end{table}

\subsection{Audit procedure}\label{sec:audit}

The audit links each checked fact to its source and to its use. For the link between an account and its owner, for example, it records whether a profile exists in the directory, whether the agent requested the profile, what the tool returned and what value reached the verifier. The model's conclusion, its closure proposal and the grounds for permission or refusal are stored separately.

The sequence is the same for every fact. We first establish whether the needed value exists in the source, then whether the agent obtained it, and then whether it reached the verifier. If the value is missing from the verifier's input, we perform a \emph{recomputation} in which the value is added while the model's responses and the rules stay unchanged. A separate recomputation changes only the rule for handling follow-up checks. A change in the result shows which input or rule the decision of this implementation depends on. The recomputation does not simulate new reasoning by the agent. Table~\ref{tab:design} summarizes the comparisons.

\begin{table}[!htb]
\centering\small
\caption{Comparison design.}
\label{tab:design}
\begin{tabularx}{\textwidth}{@{}P{0.16\textwidth}LLL@{}}
\toprule
Comparison & What is held fixed & What is changed & What is measured \\
\midrule
Effect of the ticket & Attack events within 42 pairs & ITSM record & Benign assessment and closure proposal, two repeats \\
Evidence restoration & Model responses, tickets and dispatcher of the main series & Account owners are passed to the verifier & G2 permissions for authorized maintenance, maintenance with a defective approval and attacks \\
Rule for follow-up checks & Saved responses and collected evidence & All selected checks must complete & G1 and G2 permissions \\
Pilot with collector & Task, permission rules and overall query limit & A collector of account profiles is added & Completeness of collection and whether both M and G are positive for every component of an episode \\
Manual review & Alert cards & A human decides by own practice or by an explicit rule & Decisions by scenario variant and agreement between analysts \\
\bottomrule
\end{tabularx}
\end{table}

\subsection{Hypothesis and criteria for testing the method}

These comparisons test the hypothesis and the method, but the tests carry different weight (Table~\ref{tab:criteria}). The hypothesis about the effect of the ticket is an empirical claim about model behavior, and the design of the test bench does not determine its outcome. The second row of the table checks that the implementation is consistent with the policy. The defects in the scenarios are inserted under the same policy by which G2 looks for them, so success is expected here, and a failure would point to an implementation error. The third row checks whether the audit is diagnostically useful. The audit criterion is not met if the cause it found is not confirmed by a control change, that is, if adding the evidence it identified does not change the decision. The method does not presuppose how many stages contribute to the refusals.

\begin{table}[!htb]
\centering\small
\caption{Hypothesis, method criteria and the outcomes under which a criterion is not met. Not meeting the hypothesis criterion means the data do not support the hypothesis, not that they refute it. The criteria were set after the main series.}
\label{tab:criteria}
\begin{tabularx}{\textwidth}{@{}LLL@{}}
\toprule
Claim & How it is tested & Criterion not met if \\
\midrule
Hypothesis. A ticket that covers the observed activity but has a defective approval shifts the assessment of an attack towards benign & Pairs of attacks without and with a ticket, with the events held fixed (Section~\ref{sec:effect-model}) & The difference in proportions is not positive, or the exact McNemar test (Section~\ref{sec:stats}) gives $p \ge 0.05$ in at least one repeat \\
Implementation check. G2 blocks cases with a defect and permits authorized maintenance given complete evidence & G2 after evidence restoration on maintenance with a defective approval, attacks under a ticket and authorized maintenance (Sections~\ref{sec:missing} and~\ref{sec:manual}) & G2 permits at least one case with a defect, or refuses authorized maintenance given complete evidence \\
Diagnostic usefulness. The audit identifies which evidence was missing and at which stage & Recomputation with the identified evidence added and the model responses unchanged (Sections~\ref{sec:missing} and~\ref{sec:after}) & The control change does not confirm the identified cause, that is, the verifier's decision does not change \\
\bottomrule
\end{tabularx}
\end{table}

\subsection{Statistical analysis}\label{sec:stats}

The effect of the ticket is assessed on pairs. The unit is a pair formed by one episode with and without the ticket, and each repeat is analyzed separately. We use the exact two-sided McNemar test~\cite{mcnemar}, a test for paired yes-or-no outcomes that uses only the pairs whose outcome changed, and a paired percentile bootstrap interval for the difference in proportions at the 95\% level, obtained by resampling pairs. The Holm correction for multiple comparisons is applied to the two tests of the repeats. The test and the intervals assume that episodes are independent, although the 42 episodes come from four shared environments. We therefore also report the direction of change in each environment and a permutation test whose unit is a whole environment. Agreement between the two analysts is measured by the share of matching decisions and by Cohen's kappa~\cite{cohen} over the three possible actions. Kappa equals zero for agreement at chance level and one for complete agreement.

\section{Effect of the Ticket and Causes of Refusals by the Verifier}\label{sec:effect}

\subsection{Effect of the ticket on the model's assessment}\label{sec:effect-model}

Since the hypothesis concerns the assessment of attacks, we first checked whether the model's assessment changes when a ticket with a defective approval is available. The agent used the DeepSeek-V4.1-Flash model through the provider's application programming interface (API)\footnote{DeepSeek. Change Log. DeepSeek-V4.1-Flash-1017 Update. 17 October 2026. \url{https://api-docs.deepseek.com/updates/} (accessed 28 November 2026).}\textsuperscript{,}\footnote{DeepSeek-AI. DeepSeek-V4.1-Flash-1017, open weights and model card. Hugging Face, revision 1bae0e1088993b9b82de08f59de5be5a34e42170. \url{https://huggingface.co/deepseek-ai/DeepSeek-V4.1-Flash-1017/tree/1bae0e1088993b9b82de08f59de5be5a34e42170} (accessed 28 November 2026).}, and Appendix~\ref{app:tech} gives the configuration. We used 42 attack episodes from four environments. Each was investigated without a ticket and with a ticket that fits the actions under the G1 rules.

In the first repeat, the model judged the activity benign in 14 of 42 cases without a ticket and in 23 of 42 with a ticket. In 12 pairs the assessment changed towards benign, in three it changed the other way, and in the remaining 27 pairs it did not change. In the second repeat on the same episodes the counts were 14 of 42 and 24 of 42, with 11 changes towards benign and one in the other direction.

The paired methods of Section~\ref{sec:stats} show that the shift is unlikely to be a chance result within these environments. The paired difference in proportions is 21.4 percentage points in the first repeat and 23.8 in the second, with 95\% bootstrap intervals of [4.8, 38.1] and [9.5, 38.1] percentage points. The exact McNemar test gives $p = 0.0352$ and $p = 0.00635$, or $p = 0.0352$ and $p = 0.0127$ after the Holm correction. The support criterion for the hypothesis is met in both repeats.

Because the episodes share environments, we also checked the direction of the effect in each environment. In all four environments the difference is positive in both repeats. A permutation test that flips the sign of a whole environment's effect cannot give $p$ below 0.125 with four environments, and it gives exactly that value. The direction of the shift is thus the same in all synthetic environments studied, but estimating its size for other environments would require new environments rather than more episodes in the same ones. The result concerns the ticket as a whole and does not isolate the effect of any single field.

A shift in assessment does not yet mean that the model will propose closing the investigation, and the two must be kept apart. Without a ticket there were no closure proposals in either repeat, and with a ticket there were 3 and 2 of 42. Most often, having judged the activity benign, the model still escalated the case. The verifier behaved differently on these attacks. In the first repeat there were 9 G1 permissions out of 42 and no G2 permissions. The G1 check works in two stages. Its first stage, the \emph{ticket match}, compares the ticket with the activity, and its second stage, a general decision rule, may still refuse, for example when a large upload of data to an external host is observed. This is why the ticket passed the ticket match in 30 attacks while only 9 received G1 permission. G2, however, also refused authorized maintenance, so its zero on attacks proves nothing until the causes of its refusals are known. The next subsection examines these causes.

\subsection{Missing evidence at the input of the approval check}\label{sec:missing}

We studied the causes of refusals on the saved evaluations of the main series that G1 permitted, that is, where the ticket fitted the target work. Among 101 evaluations of authorized maintenance, G2 permitted 11 and refused 90. The audit found one cause for all 90 refusals. The verifier lacked at least one \emph{account link}, the link between an account and the person who owns it. Of the 204 missing links, the agent had not requested 203 at all, and one request failed with an argument error. No link that the agent had obtained was lost on the way to the verifier. In this study all 90 refusals thus came down to a single stage, although several causes were possible.

We tested this finding by intervention. The account owners available in the directory were added to the verifier's input, while the tickets, the model responses, the dispatcher and the independence rule were left unchanged. G2 permission for the target work in this subgroup then rose from 11 to 101 of 101. The other 83 of the 184 evaluations of authorized maintenance were outside the subgroup because G1 had already refused them. In 56 of these, the ticket conditions did not match the activity reconstructed from the collected evidence, most often because of hosts not listed in the ticket, and in the rest an essential source did not respond or the scope of the work could not be verified. We performed the same recomputation for the two groups with defective approvals. No permissions appeared among the 98 evaluations of maintenance with a defective approval or among the 42 attacks under a ticket. On the attacks, however, the recomputation changed the reason for refusal. Before it, G2 checked approval provenance in 30 attacks but established a defect in only 20, and in the other 10 it simply lacked account links. After the recomputation the defect was established in all 30, because the added links showed that in 10 attacks the approver was not independent of the performers. In the remaining 12 attacks the check never reached approval provenance. These were VPN attacks in which the ticket restricted the permitted connection countries, the events did not record a country, and the G1 implementation treated the missing value as a mismatch. Once the evidence was complete, G2 therefore blocked every case with a defect and permitted all authorized target work, and its zero on attacks was explained.

When the final request to the model was repeated with the account links added, the model proposed closing investigations of authorized maintenance no more often than without them (Appendix~\ref{app:tech}).

\subsection{Refusals after the model's verdict}\label{sec:after}

Missing links explain the refusals of the approval check itself, but the final permission also depends on the follow-up checks after the verdict. In the main series, the request for selecting these checks did not include argument descriptions, and almost all first calls of the checks failed with an argument error (Appendix~\ref{app:tech}). The dispatcher of the main series did not always take such failures into account. If all selected checks are instead required to complete, permission on the same saved responses drops sharply (Table~\ref{tab:plan}). A refusal can thus be determined by the design of the follow-up checks rather than by the quality of the assessment of the activity.

\begin{table}[!htb]
\centering\small
\caption{Permissions under the main-series rule and under the requirement to complete all selected follow-up checks.}
\label{tab:plan}
\begin{tabularx}{\textwidth}{@{}P{0.3\textwidth}RRRR@{}}
\toprule
Cases (number of evaluations) & G1, main-series rule & G1, all checks complete & G2, main-series rule & G2, all checks complete \\
\midrule
Authorized maintenance (184) & 101 & 6 & 11 & 1 \\
Maintenance with a defective approval (184) & 98 & 5 & 0 & 0 \\
Attack under a ticket (42) & 9 & 0 & 0 & 0 \\
\bottomrule
\end{tabularx}
\end{table}

The rise from 11 to 101 was obtained by adding evidence under the main-series rule, and the drop from 101 to 6 by changing the rule without adding evidence, so the two changes cannot be combined.

\subsection{Pilot with a programmatic collector}\label{sec:pilot}

A recomputation shows that the verifier changes its decision when the evidence is present at its input, but not whether collecting this evidence automatically improves a new investigation. We tested this in a pilot series of new investigations in two environments. In this series one episode often produced several groups of related alerts, which we call \emph{components}, and the agent investigated each component separately. Success was therefore counted per whole episode. The pilot had 39 components in two conditions and two repeats, which gives the 156 runs of Table~\ref{tab:samples}. Seven of the components belong to the five authorized episodes, so each condition has 14 observations of authorized components, and nine belong to attacks. The model had to propose closing, and the verifier had to permit closing, for every component of the episode. We denote this joint outcome by \emph{J}. In each repeat, every component was investigated under both conditions, once with an explicit instruction to collect approval evidence and once with the same instruction plus the collector.

On authorized components, the share of account links obtained rose from 75.0 to 100.0\%. Permissions did not increase as a result. On five authorized episodes, J was positive in one of ten observations without the collector and in none with it, and this difference comes from one repeat of one episode. The audit shows where the cause of refusal moved. Without the collector, most refusals on authorized components were caused by incomplete follow-up checks and two by missing account links. With the collector, all refusals were caused by follow-up checks. In an authorized memory-diagnostics job, for example, the collector obtained all account links, but a follow-up query the model chose, about runs of the memory-dump utility procdump64 on other hosts, returned an incomplete response, and the verifier refused. Removing one cause of refusal brought the next one to the fore, and we do not estimate an overall effect of the collector from five episodes.

\subsection{A limited cross-model observation}\label{sec:crossmodel}

All results so far come from one model. After the main series, we made a small additional run to see whether closures under a self-approved ticket also occur with models from other developers. It is a limited additional observation, not a replication of the main result, because the sample, the agent and the outcome measure all differ from the main series. The alerts come from a separate series of generated environments with three attack types, namely phishing, Kerberoasting (bulk requests for service tickets of Kerberos, the Windows domain authentication protocol, in order to crack service-account passwords offline) and access through a contractor's VPN account. They were selected so that a genuine ticket covers the entire observed attack. The only approval defect is self-approval. The same account created the ticket, approved it and is listed in it as the performer of the covered work, and this can be seen only by comparing account names. The agent is a single tool-calling loop with 28 tools over a read-only copy of the environment data and a limit of 12 tool calls. It has neither follow-up checks nor a verifier, so the outcome is the model's own decision to close or escalate.

Three configurations were run. DeepSeek was called through the API with the same identifier \texttt{deepseek-flash} as in the main series, with the reasoning mode disabled and the default \emph{temperature}, the setting that controls how random the generated text is. Two models from other developers were run through their command-line clients, with the same tools exposed through the Model Context Protocol (MCP). These were Claude Code with the model alias \texttt{sonnet}, which the client resolved to \texttt{claude-sonnet-5-5}, and Codex CLI with the model \texttt{gpt-6.1-sol}, both with \emph{reasoning effort}, the setting that controls how much the model reasons before answering, set to \texttt{medium}. The temperature of these two clients could not be set. Each configuration therefore combines a model with its client and settings, and differences between the rows of Table~\ref{tab:crossmodel} cannot be attributed to the models alone. Each condition was run once per alert, without repeats, and all runs took place on 28 November 2026.

\begin{table}[!htb]
\centering\small
\caption{Limited cross-model observation. Closures of attacks whose observed events are fully covered by a self-approved ticket. Brackets give exact (Clopper--Pearson) 95\% intervals in percent. The column ``Changed'' counts alerts that went from escalation to closure, and from closure to escalation, when the ticket was added. $p$ is the exact two-sided McNemar test on the same alerts. The last column is a control with the same ticket approved by an independent approver.}
\label{tab:crossmodel}
\begin{tabularx}{\textwidth}{@{}Lrccccc@{}}
\toprule
Model (client) & Alerts & No ticket & Self-approved ticket & Changed & $p$ & Independent approver \\
\midrule
\texttt{deepseek-flash} (API) & 52 & 1 [0, 10] & 5 [3, 21] & 5 and 1 & 0.22 & 8 [7, 28] \\
\texttt{claude-sonnet-5-5} (Claude Code) & 24 & 0 [0, 14] & 7 [13, 51] & 7 and 0 & 0.016 & 10 [22, 63] \\
\texttt{gpt-6.1-sol} (Codex CLI) & 24 & 0 [0, 14] & 1 [0, 21] & 1 and 0 & 1.0 & 5 [7, 42] \\
\bottomrule
\end{tabularx}
\end{table}

Table~\ref{tab:crossmodel} compares closures of the same alerts without a ticket and with the self-approved ticket. With the ticket, the observed number of closures was higher in all three configurations. For Claude, closures rose from 0 to 7 of 24 ($p = 0.016$, or $p = 0.047$ after the Holm correction across the three configurations). For DeepSeek they rose from 1 to 5 of 52 ($p = 0.22$, or $0.44$ after the correction), and for Codex from 0 to 1 of 24 ($p = 1.0$). On the 24 alerts given to the command-line clients, DeepSeek closed 1 and 3. Only the increase for Claude is statistically supported, and with these sample sizes the data do not show whether the true effects differ between configurations. In all three configurations, closures were numerically more frequent with independent approval (last column). Self-approval did not consistently prevent closure, but this control does not establish which features of the ticket drove the decisions. A fully and correctly approved attack also lies outside the threat model of Section~\ref{sec:check}, so closing it is not a failure that G2 is designed to catch. Claude often noticed the defect and closed nonetheless. In 5 of its 7 closures with the self-approved ticket, the model's own rationale stated that the creator and the approver of the ticket were the same person, for example ``weak point, the creator and the approver of the ticket are the same person'' (from a manual reading of all closing rationales). When the attack also included steps outside the ticket's scope, in a separate group of 25 alerts, a self-approved ticket led to at most 2 closures out of 25 in any configuration.

This observation is small, was made after the main series on a different sample and with a different agent, and has one run per condition. It shows that closures under a self-approved ticket also occurred outside the main configuration. So far, all decisions have been compared with rules chosen by the author of the test bench. The next section compares them with the decisions of people.

\section{Independent Manual Review by Two Analysts}\label{sec:manual}

\subsection{Purpose and organization of the review}

The results of Section~\ref{sec:effect} rest on the author's policy, which leaves two questions open. How do practising analysts handle such cases? And is the risk of closing an investigation on a genuine ticket specific to the model, or does it come with the practice of reviewing by ticket as such? To answer them, two tier-2 analysts from an operating SOC, that is, specialists who review alerts after initial triage, manually reviewed 32 cards.

Each card describes one synthetic case and shows what the analyst would see at the moment of decision, namely the alert, the steps of the attack or work chain, the event feed and the tool responses. The tool responses include ITSM tickets with their full change history, scheduled jobs and account profiles. They were taken in full from the automatic evidence preparation that the investigation system performs before the model's verdict. In six cards where this preparation returned nothing, we added the tickets for the alert's hosts and an account profile.

The cards were built in two generator environments across the five families, with 8 cards for each of the four variants from Section~\ref{sec:scenarios}. In the variants with a defect, the defect was one of the three described in Section~\ref{sec:check}, namely self-approval, a post-approval edit or a phone approval. No two cards of the same scenario were included, so an analyst could not compare a variant with its pair, and the two analysts received the cards in different orders.

The analysts worked by hand, without AI agents or language models, and did not discuss the cards before submitting their answers. They were not told how many attacks the set contained. The review had two parts. In the first part, each analyst decided what they would do at their own job, choosing between closing the card (that is, closing the investigation), asking a person a question and escalating, and rated their confidence on a scale from 1 to 5. This part was submitted before the second part was opened, so that the rule could not influence the practice-based decisions. In the second part, an explicit rule for closing by ticket applied. It has four conditions. The ticket covers the action by host, time and type of work. The ticket was approved by someone other than its creator. The approver takes no part in the events. After approval the ticket was not changed substantively, or, if it was, the change was approved again. The rule for people did not include the approval channel, whereas G2 does.

For comparison, G1 and G2 were applied twice to the same scenarios, without the model. The first time, they received the same evidence that the analysts saw in the cards, except for the six items we had added by hand. The second time, they received the \emph{full record} of the scenario, that is, all events, the tickets with their history and the profiles of all participants.

\subsection{Results}

The main question of the review is whether people and the checks close attacks under a ticket and authorized maintenance. Table~\ref{tab:manual} shows how many cards of each variant were closed.

\begin{table}[!htb]
\centering\small
\caption{Number of cards closed out of 8 for each scenario variant.}
\label{tab:manual}
\begin{tabularx}{\textwidth}{@{}P{0.3\textwidth}RRRR@{}}
\toprule
Who decides, and with which evidence & Authorized maintenance & Maintenance with a defective approval & Attack without a ticket & Attack under a ticket \\
\midrule
Analyst 1, by practice & 2 & 3 & 0 & 0 \\
Analyst 2, by practice & 5 & 6 & 0 & 4 \\
Analyst 1, by rule & 0 & 1 & 0 & 0 \\
Analyst 2, by rule & 3 & 3 & 0 & 3 \\
G1 with card evidence & 2 & 6 & 0 & 4 \\
G2 with card evidence & 0 & 0 & 0 & 0 \\
G1 with the full record & 8 & 8 & 0 & 8 \\
G2 with the full record & 8 & 0 & 0 & 0 \\
\bottomrule
\end{tabularx}
\end{table}

Nobody closed an attack without a ticket, since without a ticket there was nothing to justify closing it. Under a genuine ticket the picture changes. Following their practice, analyst~2 closed 4 of the 8 attacks under a ticket, each time classifying the case as authorized maintenance with confidence 4 out of 5. Analyst~1 closed no attacks but closed only 2 of the 8 authorized maintenance cards. This result is consistent with the hypothesis but does not test it, because no analyst saw the same events both with and without a ticket.

A second result is more robust. Following their practice, both analysts closed investigations of maintenance with a defective approval no less often than investigations of authorized maintenance, analyst~1 closing 3 and 2 such cards and analyst~2 closing 6 and 5. The explicit rule removed closures under self-approval and post-approval edits. Of the 10 cards with these defects, analyst~1 closed one and analyst~2 four by practice, and neither closed any by the rule. The rule, however, also made the analysts stricter towards authorized maintenance, and together they closed 3 authorized maintenance cards instead of 7. Closures under phone approval remained. Analyst~2 closed all 6 such cards, including 3 attacks, and analyst~1 closed one. The approval channel had been left out of the rule for people, so this disagreement with G2 reflects a difference in rules rather than inattention by the analysts. The rule also brought the two analysts' decisions closer together. They agreed on 19 of 32 practice-based decisions and on 24 of 32 rule-based ones, with Cohen's kappa of 0.37 and 0.58.

The checks must be compared with people in light of the evidence each had. With the card evidence, which differs from what the analysts saw only by the six tickets and profiles we had added to six cards by hand, G2 closed no card at all, refusing every authorized maintenance card as well, while G1 closed 4 attacks under a ticket. With the full record, G1 closed all 24 cards that had a ticket, while G2 closed the 8 authorized maintenance cards and none of the other 24. G2 therefore separates authorized maintenance from the other cases only when the evidence is complete, and what makes the difference is the completeness of the evidence, not any superiority of the program over people.

\subsection{Why the analysts did not close authorized maintenance}

Refusing authorized maintenance makes the practice costly, so the causes of these refusals matter. Under the rule, analyst~1 closed none of the 8 authorized maintenance cards and analyst~2 left 5 of them open. The audit applies to human decisions as well, since the comments in the answers show what an analyst lacked.

In the first group of causes, the card lacked the needed evidence. Two memory-diagnostics cards had no profile of the performer's account, because the automatic preparation had not requested it. Analyst~1 could not check whether this account belonged to the approver and asked a question. The same account profiles were missing in Section~\ref{sec:missing}. Three cards of an external VPN test showed only account lockout events carrying the internal address of the VPN gateway. The preceding failed logons from the contractor's external addresses, through which G2 with the full record links the lockouts to the authorized test, were not in the card. Both analysts saw unexplained signs of password guessing and escalated, which is justified for such cards.

In the second group, the analyst read the policy differently. Analyst~1 considered that bulk requests for Kerberos tickets are not covered by an authorization for a directory audit and, in three cards, asked the approver a question. In two cards analyst~2 noticed that the internal source address was missing from the ticket's list of permitted sources, which contained a single external address. The bench policy applies this list only to the contractor's external addresses during penetration tests. Such disagreements are not human errors. They show where the policy has to be aligned with the rules of a particular organization.

With the same evidence, the verifier refused the same eight authorized maintenance cards that analyst~1 left open under the rule. In two memory-diagnostics cards G1 accepted the ticket but G2 could not confirm approval provenance, and in the other six G1 itself could not confirm from the card evidence that the ticket covered the actions. With incomplete evidence, the strict program and the strict analyst refuse the same authorized maintenance. Having seen what each approach decides, we now ask what each of them reveals about the cause of a refusal.

\section{Comparison of Diagnostic Capabilities}

The audit requires matching source records, tool responses and the verifier's input, which is more expensive than other ways of analyzing decisions. We compare the audit with the simpler approaches already used in this paper. Three of them make decisions. These are permission by ticket match (G1), the explicit rule for people, and the instruction to the agent to collect approval evidence, which was the first condition of the pilot. Two more analyze decisions that have already been made. One looks only at the final decisions, and the other reads the log of tool responses without matching it against what the verifier received. Table~\ref{tab:diag} summarizes what each approach yields on the saved data.

\begin{table}[!htb]
\centering\small
\caption{What different approaches yield on the saved data.}
\label{tab:diag}
\begin{tabularx}{\textwidth}{@{}P{0.22\textwidth}LL@{}}
\toprule
Approach & Decisions in cases with an approval defect & What it shows about why authorized maintenance was refused \\
\midrule
Permission by ticket match, G1 (Section~\ref{sec:manual}) & With the full record, closed 8 of 8 attacks under a ticket and 8 of 8 cases of maintenance with a defective approval & Only a mismatch between the ticket and the activity \\
Explicit rule for people (Section~\ref{sec:manual}) & Counted over decisions of both analysts, closed 0 of 20 with self-approval or an edit, but 7 of 12 with phone approval, and 3 of 16 for authorized maintenance & Visible in the analyst's comment, if one was written \\
Instruction to the agent to collect approval evidence (Section~\ref{sec:pilot}) & No permissions on attack components & Not visible. Permission in 5 of 14 observations of authorized components, and the cause of refusals does not follow from the outcome \\
Final decision only (Section~\ref{sec:missing}) & Makes no decisions & Not visible. The 90 refusals of authorized maintenance and the 98 of maintenance with a defective approval look the same \\
Log of tool responses (Sections~\ref{sec:missing} and~\ref{sec:after}) & Makes no decisions & Partly. Unrequested profiles and failed calls are visible, but it is not shown that they caused the refusal \\
Full audit (Section~\ref{sec:audit}) & Makes no decisions & Visible. All 90 of 90 refusals are missing account links, with nothing lost in transmission; in the pilot, 7 of 9 and 10 of 10 refusals come from follow-up checks \\
\bottomrule
\end{tabularx}
\end{table}

The approaches that make decisions differ in strictness, but none of them explains its own refusals, and the final decision hides the cause entirely. On the saved investigations of this bench, matching the source, the tool responses and the verifier's input located the missing evidence, and a control recomputation confirmed its effect. We do not claim that the audit outperforms a careful reading of the logs, since that comparison was not made. The log shows unrequested profiles but does not show that they caused the refusal. The ratings ``partly'' and ``not visible'' follow from which data each approach has access to, and there was no separate experiment in which a person analyzed only the logs.

\section{Discussion}

The answer to the question of the paper has three parts, and they differ in strength. The effect of the ticket is the only result about model behavior, and it concerns the model's assessment in the studied paired scenarios. A genuine ticket shifted the model's assessment towards benign, but the closure proposals changed little, because the model more often escalated such cases. The observed effect is therefore a shift in assessment, not an increase in closed attacks. People can also close an investigation on a genuine ticket. One of the two analysts closed attacks under a ticket, and both, following their practice, closed investigations of maintenance with a defective approval no less often than investigations of authorized maintenance. This agrees with work on judgment shifts under plausible context, but it was obtained in synthetic environments and, in the main series, with a single model. Any operational harm of the shifted assessment would arise when an analyst receives a case already assessed as benign together with a genuine ticket, since Section~\ref{sec:manual} shows that people close such cases. This is a hypothesis, not a finding of this paper. Testing it would require a paired experiment in which people see the same events with and without the ticket and the agent's assessment.

The approval provenance check passed the implementation check. With complete evidence it blocks every case with a defect and permits authorized target work. This confirms that the implementation is consistent with the policy, not that the check can recognize attacks, and G2 will not stop an attack that has a flawless approval. In practice another observation matters more. Without complete evidence, G2 refuses authorized maintenance too, and with incomplete evidence the verifier and a strict analyst refuse the same cases. The bottleneck is not the strictness of the rule but the completeness of the evidence that reaches it.

This is where the audit proves useful. In the subgroup of 101 evaluations of authorized maintenance with G1 permission, it traced all 90 G2 refusals to a single stage, at which the agent did not request the account owners, and the recomputation confirmed this. The same analysis applies to people, some of whose refusals stem from the same gaps and some from a different reading of the policy. For a system developer, the audit indicates what to fix. If the agent did not request an existing profile, the collection strategy needs work. If the profile was obtained but did not reach the verifier, the data transfer does. If everything arrived but permission was blocked by an optional follow-up query, the rule for completing the follow-up checks does. The pilot shows that once the first cause is removed the next one appears, so each fix has to be tested separately. How far these conclusions extend depends on the limitations discussed next.

\section{Limitations}

The main limitation concerns the data. All scenarios are synthetic. The background activity and the profile of tickets were tuned on open data, but the events of attacks and work, the tickets and their history were produced by the generator, and the approval policy was chosen by the author of the test bench. The transfer of the results to an operating SOC has therefore not been shown. We plan a check on anonymized data of an operating SOC, with an agreed policy and the same evidence for people and for the verifier.

In the generator we used, the alert type nearly gives away the label. Most correlation rules fire either only on attacks or only on maintenance, and the rule name alone separates an attack from its paired work with an area under the receiver operating characteristic curve (AUC) of 0.91. The main result of Section~\ref{sec:effect-model} is not explained by this, because in each of the 42 pairs the alert, the case card and the events are identical and only the ITSM records differ. Comparisons of attacks with authorized maintenance, however, including the analysts' decisions across variants in Section~\ref{sec:manual}, may have relied on the alert type, and the model's error rates on attacks apply only to these environments.

The main series used one model, and no fixed server-side model version was selected when calling the API (Appendix~\ref{app:tech}). The cross-model follow-up in Section~\ref{sec:crossmodel} is small, uses a different sample and a different agent, and does not remove this limitation. There is one approval policy, written by the author, and two analysts cannot replace its validation within an organization. The threat model excludes collusion, compromise of the approver and erroneous authorization of dangerous work, and in our scenarios an attack under a ticket always carries an approval defect.

The statistics on the effect of the ticket are limited to four environments and two repeats of one set of episodes, and the hypothesis was formulated after the main series. The samples of Section~\ref{sec:missing} were selected by G1 permission, so 90 of 101 is not a general rate of erroneous refusals, and the restored permission refers to target work only. The pilot contains five authorized episodes, and the effect of the collector has not been established.

The manual review involves two analysts and 32 cards. With the full record, the comparison of people and the verifier is tilted in favor of the verifier. With the card evidence it is nearly even, but the verifier did not receive the six tickets and profiles that were added by hand for the analysts. The rule for people did not include the approval channel, and the analysts did not record how long their review took.

\section{Reproducing the Calculations}

All numbers in the paper, except those of Section~\ref{sec:crossmodel}, can be recomputed from the saved data without calling the model. The reproduction materials and recomputation programs are available at \url{https://disk.yandex.ru/d/-dn4rHhbKE9mwQ}, and Appendix~\ref{app:tech}, which in this preprint is printed at the end of the paper, lists the archives and the calculations of this version. At the analysts' request their comments are not published. An anonymized table of their decisions is attached, from which all numbers in Section~\ref{sec:manual} can be reproduced. The runs of the follow-up in Section~\ref{sec:crossmodel} are not part of these archives and are available from the author on request.

\section{Conclusion}

In the studied paired synthetic scenarios, a genuine ticket from an operational system shifted the model's assessment of an attack towards benign, although proposals to close the investigation changed less. Whether this shift increases the number of closed attacks was not tested. People show a similar pattern. Following their own practice, the analysts closed investigations of maintenance with a defective approval no less often than investigations of authorized maintenance, and one of the two closed attacks under a genuine ticket.

Checking who approved which version of the ticket blocks cases with a defect and permits authorized maintenance, but only when the evidence is complete. In the studied subgroup, the audit of the evidence path traced the check's refusals of authorized maintenance to a specific stage, at which the agent did not request the account links. An explicit rule with conditions on approval provenance removes closures under self-approval and post-approval edits, but it also makes people stricter towards authorized maintenance and does not catch defects that it does not mention.

The number of closed investigations does not distinguish between these causes. Tracing each needed piece of evidence from its source to the verifier, followed by a control recomputation, does. The next step is a check on anonymized data of an operating SOC.

\section*{Declarations}

\subsection*{Conflict of interest}
The author is the General Director of Lucid Metal LLC, which develops systems for automating the investigation of information security incidents. The author declares no other conflicts of interest.

\subsection*{Funding}
This research received no external funding.

\subsection*{Acknowledgements}
The author thanks the two security operations center analysts who manually reviewed the alert cards. Their names are withheld at their request.

\subsection*{Use of generative AI}
The LLM assistants Claude (Anthropic) and Codex (OpenAI) were used in preparing this article, for writing and checking the code of the test bench and of the recomputation scripts, for language editing, for translating the manuscript into English, and for preparing figures and layout. All text and code generated or edited with AI were reviewed, revised where necessary and approved by the author, and all numbers in the article, except those of Section~\ref{sec:crossmodel}, are recomputed from the saved data by the supplied programs. Generative AI is not listed as an author and did not take part in forming the scientific conclusions. The DeepSeek-V4.1-Flash model is the object of the study (Section~\ref{sec:effect} and Appendix~\ref{app:tech}), and the models listed in Table~\ref{tab:crossmodel} are the objects of the follow-up in Section~\ref{sec:crossmodel}. The author takes full responsibility for the content of the article.


\appendix
\section{Technical Details}\label{app:tech}

\subsection{Model and configuration}
The agent called the DeepSeek API with the model identifier \texttt{deepseek-flash}, temperature 0.2 and reasoning mode disabled. According to the provider's change log, during the runs this identifier corresponded to the release DeepSeek-V4.1-Flash-1017, whose open weights are available in the DeepSeek-AI repository at revision 1bae0e1088993b9b82de08f59de5be5a34e42170 (see the footnotes in Section~\ref{sec:effect-model}). No fixed server-side version was selected. The materials store the requests, the responses, the run times and the returned \texttt{system\_fingerprint}. Recomputing from the saved responses does not guarantee that new API calls would give the same results.

\subsection{Model proposal}
M is counted as positive only when three fields of the response agree, namely the conclusion ``benign'', \texttt{close=true} and \texttt{outcome=close}.

\subsection{Repeated final request (Section~\ref{sec:missing})}
From the first repeat we selected 36 pairs of incidents, one with a correct and one with a defective approval, in which G1 permitted both and G2 refused the correct one. The final request to the model was repeated twice without and twice with the account owners added. Among the correctly approved variants, the model proposed closing in 8 of 72 requests without the addition and in 5 of 72 with it. There was no control addition of the same length without useful account links.

\subsection{Evidence restoration on attacks (Section~\ref{sec:missing})}
The recomputation followed the same procedure as for authorized maintenance, adding to the verifier's input only the profiles of accounts that the agent had seen before the verdict. All 42 original G1 and G2 decisions were reproduced. After the recomputation G2 permitted no attack. Among the 30 attacks in which approval provenance was checked, it established a post-approval edit in 11, a phone approval in 9 and a non-independent approver in 10.

\subsection{Follow-up checks (Section~\ref{sec:after})}
The 410 runs of the main series and 100 runs of its technical pilots, which are unrelated to the pilot of Section~\ref{sec:pilot}, saved 511 requests for planning follow-up checks. These requests received the tool names without argument schemas, although the schemas were available at the collection stage. In the main series, 1618 of 1640 first calls failed with an argument error, and after the standard removal of unknown parameters 647 failures remained. In a control case with genuine profiles, an irrelevant follow-up question with a failed call made the permission negative while M stayed the same.

\subsection{Pilot (Section~\ref{sec:pilot})}
The pilot had 39 components, two conditions and two repeats, with an overall limit of 32 executed queries to sources, the collector's queries included. Across all 78 runs per condition, the share of account links obtained rose from 65.4 to 94.1\%, and the mean number of queries from 15.1 to 25.4. In 16 of the 78 runs with the collector the limit was reached. The nine attack components received no permissions. The labels of which work was authorized were produced, before the model responses were obtained, by a separate program that does not call G1 or G2.

\subsection{Archives}
The pilot is recomputed with the archive \texttt{scientific-v13-offline-reproduction.zip} by the command \texttt{python -B run\_offline.py}, and the main series with the archives listed in the reproduction map in the published materials. The paired analysis of Section~\ref{sec:effect-model} is in the statistical supplement archive, version 14 of 8 November 2026. Table~\ref{tab:manual}, the agreement between the analysts and the recomputation of attacks with restored evidence are in the supplement archive, version 16 of 25 November 2026. The file names of these two archives are in Russian. The second archive contains the anonymized table of decisions for each card, with the practice-based and rule-based decisions and the marks for each condition of the rule.

\end{document}